\documentclass{article}
\PassOptionsToPackage{numbers,sort&compress}{natbib}
\usepackage[preprint]{neurips_2026}
\usepackage[utf8]{inputenc}
\usepackage[T1]{fontenc}
\usepackage{amsmath,amssymb,booktabs,tabularx,microtype, dsfont}
\usepackage{xcolor}
\usepackage[colorlinks=true,allcolors=blue]{hyperref}
\usepackage{url}
\usepackage{nicefrac}
\usepackage{amsthm}
\usepackage{graphicx}
\usepackage{wrapfig}

\usepackage{booktabs}
\usepackage{enumitem}
\usepackage{xcolor}
\usepackage{adjustbox}
\usepackage{graphicx,subcaption,xcolor}

\usepackage{float}

\DeclareMathOperator*{\argmax}{\mathrm{argmax}}
\DeclareMathOperator*{\argmin}{\mathrm{argmin}}

\newcommand{\predictor}{Predictor}
\newcommand{\actor}{\mathrm{act}}
\newcommand{\critic}{\mathrm{crit}}

\usepackage[most]{tcolorbox}

\theoremstyle{plain}
\newtheorem{theorem}{Theorem}[section]
\newtheorem{lemma}[theorem]{Lemma}

\newtheorem{remark}[theorem]{Remark}

\title{Predictive Double Oracle: Learning Strategy Admission to Accelerate Equilibrium Computation}
\author{%
  Surya Murthy\thanks{Equal contribution.}\qquad
  Yue Guan\footnotemark[1] 
  \qquad
  David Fridovich-Keil\qquad
  Ufuk Topcu\\
  The University of Texas at Austin\\
  \texttt{\{surya.murthy, yue.guan, dfk, utopcu\}@utexas.edu}
}
\date{}
\begin{document}
\maketitle

\begin{abstract}
Zero-sum games with large strategy spaces often have relatively sparse Nash equilibrium supports.
The double oracle (DO) algorithm exploits this sparsity to accelerate equilibrium computation by iteratively solving restricted games and expanding their strategy sets with best responses.
However, sparse equilibrium do not necessarily translate into rapid convergence of DO.
In games with cyclic strategic interactions, DO may repeatedly admit best responses that contribute little to discovering a full-game equilibrium support, resulting in excessive iterations.
To address this limitation, we introduce Predictive Double Oracle (Predictive-DO), which formulates strategy admission as a sequential decision-making problem and learns a strategy selection policy to minimize iterations to convergence.
Predictive-DO employs an actor-critic architecture built upon best-response graphs and trained via PPO, with the critic accessing the full payoff matrix and the actor observing only the restricted game.
This design preserves finite-time convergence to a Nash equilibrium, ensures equivariance to strategy relabeling, and enables deployment on larger games without retraining or access to the full payoff matrix.
We also introduce DO-Gym, a benchmark environment for learning and evaluating strategy admission across normal-form games with diverse strategic structures, including variants subject to noise and perturbations.
Experiments on DO-Gym demonstrated up to a fivefold reduction in iterations to convergence relative to classical DO, with improvements extending to unseen game families and larger strategy spaces.
\end{abstract}

\section{Introduction}

Computing Nash equilibria in two-player zero-sum games is a fundamental task in multi-agent decision-making, with applications ranging from security resource allocation~\cite{roberson2006colonel} to poker~\cite{kuhn2016simplified, brown2018superhuman} and real-time strategy games~\cite{silver2016mastering, vinyals2019grandmaster}.
Although Nash equilibria in two-player zero-sum games can be computed in polynomial time via linear programming (LP), the computational complexity scales with the size of the explicit game representation.
Many practical games involve exponentially large strategy spaces,
making explicit enumeration of all pure strategies computationally
infeasible~\cite{lipton1994simple,jain2011double,wilder2018equilibrium, brown2018superhuman}.
Computing equilibria in such games therefore calls for methods that avoid exhaustive strategy enumeration.

In many games, Nash equilibrium supports comprise only a small fraction of the available pure strategies~\cite{czarnecki2020real}.
The double oracle (DO) algorithm exploits this sparsity by iteratively solving restricted games defined over subsets of each player's strategy space~\cite{mcmahan2003planning}.
At each iteration, DO computes a Nash equilibrium of the restricted game and queries a best-response oracle for each player against the opponent's equilibrium strategy.
If neither player can improve its payoff, the restricted equilibrium is also an equilibrium of the full game; otherwise, DO expands the restricted strategy sets with the best responses and repeats the process.
Through iterative strategy admission, DO often computes an exact Nash equilibrium without enumerating the entire strategy space.
From an optimization perspective, DO is an instance of column and constraint generation in LP, where best-response queries serve as pricing problems~\cite{dantzig1960decomposition}.
The principle of iteratively solving and expanding restricted games also underpins broader computational frameworks, such as Policy-Space Response Oracles (PSRO)~\cite{lanctot2017unified}.
Efficient construction and expansion of restricted games are therefore central to the scalability of DO and related methods.

Despite the potential computational benefits of DO, sparse Nash equilibrium supports do not necessarily imply rapid DO convergence.
Indeed, recent theoretical results establish exponential lower bounds on the number of DO iterations in certain classes of games~\cite{zhang2024exponential}.
One limitation of classical DO lies in its greedy strategy admission rule: at each iteration, DO admits strategies that maximize immediate payoff improvement against the current restricted equilibrium.
However, each admitted strategy influences not only the current restricted game but also subsequent restricted equilibria and strategy admission decisions.
Hence, maximizing immediate payoff improvement does not necessarily help reduce the number of iterations to reach a full-game equilibrium.

The limitations of greedy strategy admission become particularly pronounced in games exhibiting a \emph{spinning-top} geometry~\cite{czarnecki2020real}.
Across layers, strategies in higher layers dominate those in lower layers (transitive relationships), whereas within each layer, strategies outperform some but are outperformed by others (cyclic relationships).
In such games, classical DO may spend numerous iterations admitting strategies that exploit cyclic relationships at one level before discovering stronger strategies.
As illustrated by the layered rock-paper-scissors example in Section~\ref{subsec:spinning-top}, admitting strategies with smaller immediate payoff advantages can bypass intermediate iterations and accelerate convergence.
These observations motivate a predictive strategy admission rule that exploits the strategic structure of a game to account for the long-term effects of strategy admission rather than solely its immediate payoff advantage.

To overcome the myopia of classical DO, we formulate strategy admission as a Markov decision process (MDP), drawing inspiration from recent advances in learning-based column selection~\cite{chi2022deep}.
In this formulation, the state is the current restricted game, and each action selects strategies for admission from a candidate set of top-ranked best responses for each player.
The reward encourages reductions in the duality gap while penalizing each iteration, guiding the strategy selection policy toward faster convergence.
This formulation enables the optimization of strategy admission over the entire course of equilibrium computation rather than at each iteration in isolation.
The construction of the admissible strategy sets preserves classical DO's guarantee of finite-time convergence to a Nash equilibrium.
Furthermore, classical DO corresponds to a particular admissible policy in the proposed formulation, and an optimal strategy selection policy therefore requires no more iterations than classical DO.

To learn an effective strategy admission policy for the proposed MDP, we develop \emph{Predictive Double Oracle (Predictive-DO)}, an actor-critic architecture trained via proximal policy optimization (PPO)~\cite{schulman2017proximal}.
To capture the strategic relationships that govern equilibrium computation, Predictive-DO represents games as \emph{best-response graphs}, whose nodes represent strategies while edges encode ranked best-response relations.
Both the actor and critic employ graph neural networks (GNNs), ensuring equivariance of the actor and invariance of the critic to strategy relabeling while accommodating games with varying strategy space sizes.
To accommodate practical scenarios where the full payoff matrix is unavailable, the actor observes only the current restricted game and a candidate strategy set comprising top-ranked best responses and randomly sampled strategies.
Based on these observations, the actor selects strategies from the candidate set to expand the restricted game.
During training, the critic has access to the full payoff matrix, providing a more informative learning signal without increasing the information requirements of the actor at deployment.
When the full payoff matrix is available at deployment, the critic can additionally warm-start classical DO by identifying a favorable initial restricted game.

Evaluating and comparing Predictive-DO with other DO variants requires a standardized environment that accommodates diverse game structures, algorithmic designs, and information settings.
To this end, we develop \texttt{DO-Gym}, a standardized reinforcement learning environment built upon the Gymnasium interface that implements the proposed MDP formulation of strategy admission.
DO-Gym incorporates two categories of games: normal-form representations of classical games and synthetic games with either prescribed strategic structures or randomly generated payoffs.
Its modular design provides a unified interface for incorporating various strategy admission policies, information structures, best-response oracles, restricted-game solvers, as well as additional game families.
By supporting configurable game sampling, strategy space sizes, training mixtures, and restricted-game initialization, DO-Gym facilitates systematic evaluation of convergence efficiency, generalization across game families and sizes, robustness to noisy training data, and warm-starting.

Experiments on \texttt{DO-Gym} demonstrate that Predictive-DO substantially reduces the number of iterations to convergence, with reductions exceeding a factor of five in highly cyclic games relative to classical DO.
Furthermore, Predictive-DO accelerates equilibrium computation in previously unseen game families, suggesting that the learned policies capture strategic relationships shared across games.
Policies trained on games with 64 strategies per player can also accelerate convergence on games with up to 512 strategies per player without retraining.
The learned policies also remain effective when randomly generated games are introduced into the training set.
Together, these findings highlight the Predictive-DO's capability of training on small, fully specified games to accelerate equilibrium computation in larger games where only restricted-game information is available.

    


\begin{tcolorbox}[
colback=gray!5,
colframe=gray!40,
boxrule=0.5pt,
arc=2pt
]
\noindent Our contributions are threefold:
\begin{itemize}[leftmargin=2em, itemsep=2pt, topsep=3pt]
\item \textbf{Predictive strategy admission:}
We formulate strategy admission in DO as a sequential decision-making problem with the objective of minimizing the number of iterations to convergence.
The formulation preserves classical DO's guarantee of finite-time convergence to a Nash equilibrium under any admissible policy (Lemma~\ref{lem:Predictive DO_convergence}), while an optimal policy requires no more iterations than classical DO (Lemma~\ref{lem:Predictive DO_do_comparison}).

\item \textbf{Game-structured learning architecture:}
We develop Predictive-DO, a GNN-based actor-critic architecture that exploits the strategic relationships encoded in best-response graphs.
The architecture achieve equivariance under strategy relabeling, accommodates varying game sizes, and enables strategy selection without access to the full payoff matrix at deployment.
When the full payoff matrix is available, the critic further enables warm-starting of classical DO.

\item \textbf{Benchmark and empirical validation:}
We introduce DO-Gym, a benchmark environment for learning and evaluating strategy admission across games with diverse strategic structures, including variants subject to noise and perturbations.
Experiments demonstrate up to a fivefold reduction in iterations to convergence relative to classical DO, with improvements extending to unseen game families and larger strategy spaces.

\end{itemize}
\end{tcolorbox}

\subsection{Related Work}
\label{sec:related}

\paragraph{Double oracle variants.}
Existing extensions of DO can be broadly categorized into two families.
The \emph{first family} exploits game structure to improve the representation and expansion of restricted games.
Sequence-form double oracle (SDO)~\citep{bosansky2014exact} addresses the exponential number of pure strategies in sequential games by restricting sequences of actions rather than complete strategies, keeping each restricted game small.
Extensive-form double oracle (XDO)~\citep{mcaleer2021xdo} accelerates convergence in sequential games by allowing players to switch between existing strategies during play, reducing the number of new strategies needed.
The \emph{second family} improves restricted-game solving and best-response computation.
Online double oracle (ODO)~\citep{dinh2022online} replaces exact restricted-game equilibrium computation with online updates of strategy mixtures, providing regret guarantees against adaptive opponents.
Anytime double oracle (ADO)~\citep{mcaleer2022anytime} addresses the non-monotonic duality gap of classical DO by constructing strategy mixtures whose exploitability decreases monotonically.
In security games, \citet{jain2013security} reduce oracle costs by using fast greedy heuristics to compute improving responses instead of exact best responses.
Despite these advances, most existing approaches do not explicitly consider the long-term consequences of individual strategy admission decisions, motivating our sequential decision-making formulation.

\paragraph{Column generation methods.}
Predictive-DO is also related to recent advances in learning-based column generation (CG), which shares with DO the principle of iteratively expanding a restricted optimization problem.
One line of research focuses on learning to warm-start CG, either by predicting promising initial columns~\citep{sun2022learning} or initial dual variables~\citep{sugishita2024use}.
Another line focuses on learning which columns to admit during successive iterations.
\citet{morabit2021machine} employ supervised learning to select promising columns from those generated by the pricing problem, reducing the computational cost of solving the restricted master problem.
More closely related to our approach, RL-CG~\citep{chi2022deep} formulates column selection as a decision-making problem and employs reinforcement learning to account for the impact of current selections on future iterations.
Subsequent work extends this approach to selecting multiple columns per iteration~\citep{yuan2024reinforcement}.

The connection between learning-based CG and equilibrium computation has also recently been explored in the context of DO.
Closely related to CG warm-starting, CAP-DO~\citep{wang2026capdo} learns to initialize restricted games using the full payoff matrix before executing standard DO.
In contrast, Predictive-DO follows the second direction by learning a sequential strategy admission policy, while also supporting warm-starting through its global-information critic.
Importantly, Predictive-DO adapts learning-based column selection to two-player zero-sum games, where strategy admission may need to operate with limited information given the current restricted game, rather than access to the full payoff matrix.
This local-information formulation also provides a foundation for extending predictive strategy admission to more general frameworks such as PSRO~\cite{lanctot2017unified}, where explicitly enumerating the full strategy space is often infeasible.

\section{Problem formulation}
Consider a finite two-player zero-sum matrix game with payoff matrix
$A \in [-1,1]^{m\times n}$, where the Row Player maximizes the
payoff and the Column Player minimizes it.
The Row and Column Players have $m$ and $n$ pure strategies, respectively, with strategy sets $[m]$ and $[n]$. 
Let $\Delta_d$ denote the probability simplex over $d$ actions.
We seek a Nash equilibrium strategy pair $(x^\star,y^\star) \in \Delta_m \times \Delta_n$ satisfying
\begin{equation*}
    x^\top A y^\star
    \leq x^{\star\top} A y^\star
    \leq x^{\star\top} A y,
    \qquad
    \forall x \in \Delta_m,\; y \in \Delta_n.
\end{equation*}
In words, at equilibrium, neither player can improve its payoff by unilaterally
deviating from its equilibrium strategy.

By the minimax theorem, the equilibrium game value is unique and is given by
\begin{equation}
    v^\star
    = \max_{x \in \Delta_m}\min_{y \in \Delta_n} x^\top Ay
    = \min_{y \in \Delta_n}\max_{x \in \Delta_m} x^\top Ay.
    \label{eq:game}
\end{equation}
Both optimization problems admit linear programming (LP) formulations.
For the maximizing Row Player, the LP is
\begin{equation}
    \begin{aligned}
        \max_{x \in \mathbb{R}^{m},\, v \in \mathbb{R}}
        \quad & v \\
        \text{subject to}\quad
        & A^\top x \geq v\mathbf{1}_n, \\
        & \mathbf{1}_m^\top x = 1, \quad x \geq 0,
    \end{aligned}
    \label{eq:row-lp}
\end{equation}
where $\mathbf{1}_d$ denotes the $d$-dimensional vector of all ones.
The optimal objective value $v^\star$ is the game value, and any optimal
solution $x^\star$ is an equilibrium strategy for the Row Player.
The minimizing Column Player's LP is the dual of~\eqref{eq:row-lp}.
In practice, one can recover the Column Player's equilibrium strategy
$y^\star$ directly from the optimal dual variables associated with the constraint
$A^\top x \geq v\mathbf{1}_n$ in~\eqref{eq:row-lp}, without solving the dual LP separately.

\subsection{Double Oracle}

For large games, explicitly constructing the payoff matrix and solving the full LP can be prohibitively expensive, even when equilibria are supported on only a small subset of strategies. 
This motivates methods that incrementally identify relevant
strategies rather than enumerate the entire strategy space.

\paragraph{Double Oracle.}
The \emph{Double Oracle} (DO) algorithm~\citep{mcmahan2003planning} implements this idea by maintaining nonempty strategy subsets $I_t \subseteq [m]$ and $J_t \subseteq [n]$, where $[m]$ and $[n]$ are the pure strategy sets of the Row and Column Players, respectively.
At iteration $t$, DO first solves the restricted game
$A_{I_t,J_t} \in \mathbb{R}^{|I_t| \times |J_t|}$ to obtain an equilibrium.
Extending the restricted equilibrium distributions by zero
outside their respective subsets gives
$(x_t,y_t)\in\Delta_m\times\Delta_n$, with
$x_t^\top Ay_t=v_t$.

DO then queries a best-response oracle for each player over
its full strategy space, hence the name \emph{Double Oracle}.
Specifically, each oracle identifies a pure strategy that
maximizes its player's payoff against the opponent's current
restricted equilibrium strategy:
\begin{equation}
    i_t^+ \in \argmax_{i\in[m]}(Ay_t)_i,
    \qquad
    j_t^+ \in \argmin_{j\in[n]}(x_t^\top A)_j.
    \label{eq:br}
\end{equation}
The corresponding payoffs define bounds on the full-game value:
\begin{equation}
    L_t = (x_t^\top A)_{j_t^+}
    \leq v^\star \leq
    (Ay_t)_{i_t^+} = U_t,
    \label{eq:bounds}
\end{equation}
which leads to the duality gap defined as 
\begin{equation}
    g_t := U_t-L_t.
    \label{eq:gap}
\end{equation}
If $g_t\leq\varepsilon$, DO terminates with an $\varepsilon$-Nash equilibrium of the full game.
Otherwise, DO adds each best response to the corresponding strategy subset if it improves that player's performance relative to the current restricted equilibrium value $v_t$:
\begin{equation}
    \begin{aligned}
        I_{t+1}
        &=
        \begin{cases}
            I_t\cup\{i_t^+\}, & U_t>v_t,\\
            I_t, & \text{otherwise},
        \end{cases} 
        \hspace{+0.6in}
        J_{t+1}
        &=
        \begin{cases}
            J_t\cup\{j_t^+\}, & L_t<v_t,\\
            J_t, & \text{otherwise}.
        \end{cases}
    \end{aligned}
\end{equation}
After evaluating the newly acquired payoffs, DO solves the expanded restricted game $A_{I_{t+1}, J_{t+1}}$ and repeats.
With exact restricted-game solves and exact best-response oracles, every unsuccessful iteration adds at least one previously omitted strategy.
Thus, DO terminates after finitely many expansions in a finite game.

\begin{remark}[Nonmonotonicity of the duality gap]
    Adding best responses to the restricted game changes its equilibrium distribution. 
    %
    %
    The duality gap can therefore temporarily increase, even though DO eventually reaches zero gap in a finite game.
\end{remark}

\subsection{The Spinning Top Structure}
\label{subsec:spinning-top}
Although DO can substantially reduce computation compared with solving the full game directly, its greedy selection of best responses may lead to undesirable lengthy trajectories before convergence.
In particular, a strategy that achieves the largest payoff against the current restricted equilibrium may delay long-term progress compared to other available strategies.
The following layered rock-paper-scissors (RPS) game illustrates this limitation.

\paragraph{A layered RPS example.}
Consider a symmetric zero-sum game with a bottom strategy $B$, a middle layer $\{R,P,S\}$, and a top strategy $T$.
In the order $(B,R,P,S,T)$, the payoff matrix is
\begin{equation}
    A =
    \begin{pmatrix}
        0 & -\nicefrac12 & -\nicefrac12 & -\nicefrac12 & -\nicefrac14 \\
        \nicefrac12 & 0 & -1 & 1 & -\nicefrac14 \\
        \nicefrac12 & 1 & 0 & -1 & -\nicefrac14 \\
        \nicefrac12 & -1 & 1 & 0 & -\nicefrac14 \\
        \nicefrac14 & \nicefrac14 & \nicefrac14 & \nicefrac14 & 0
    \end{pmatrix}
    = -A^\top.
    \label{eq:rps}
\end{equation}

Note that each middle-layer strategy receives a payoff of $1/2$ against the bottom-layer strategy $B$.
The top-layer strategy $T$ receives a payoff of $1/4$ against every other strategy.
Consequently, $(T,T)$ is the unique Nash equilibrium, whose support consists of only one pure strategy per player.

Suppose we initialize DO with the restricted game $({B}, {B})$ and break the initial best-response tie in favor of $R$. 
DO algorithm produces the following expansion trajectory, which enumerates through all actions and in the end solves the full game:
\begin{align*}
    (\{B\}, \{B\})
    \to (\{B, R\}, \{B, R\})
    \to (\{B, R, P\}, &\{B, R, P\})
    \to (\{B, R, P, S\}, \{B, R, P, S\}) \\
    &\qquad \quad ~~ \to (\{B, R, P, S, T\}, \{B, R, P, S, T\}).
\end{align*}

\begin{wrapfigure}{r}{0.22\textwidth}
    \vspace{-0.2in}
    \centering
    \includegraphics[width=\linewidth]{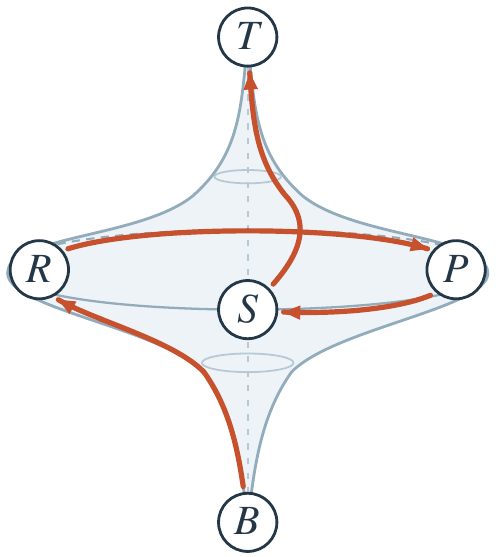}
    \vspace{-0.3in}
\end{wrapfigure}

Against $B$, a middle-layer strategy earns $1/2$, exceeding the payoff $1/4$ obtained by $T$.
After adding $R$, the restricted equilibrium places all probability on $R$, making $P$ the best response with payoff $1$.
Similarly, after adding $P$, the restricted equilibrium places all probability on $P$, making $S$ the best response with payoff $1$.
Only after all three middle-layer strategies have been added does the restricted equilibrium become their uniform mixture, against which every middle-layer strategy earns zero while $T$ earns $1/4$.

DO therefore requires four expansions and five restricted-game solves.
Its trajectory follows the game's spinning-top geometry shown at right, moving from $B$ through the cyclic RPS middle layer before reaching the pure equilibrium action $T$.
The layers are ordered by transitive strength: each middle-layer strategy earns a positive payoff against $B$, while $T$ earns a positive payoff against every other strategy.
Within the middle layer, however, $R$, $P$, and $S$ form a cycle with no uniformly dominant strategy.
Although $T$ is available to the oracles throughout, its payoff of $1/4$ is initially smaller than the payoff offered by a middle-layer response.
As a result, myopic greedy selection favors immediate exploitation over advancement to the overall stronger $T$.

\paragraph{Game of skill and the spinning-top geometry.}
The combination of transitive strength across layers and non-transitive interactions within a layer also appears in empirical studies of real-world games.
Czarnecki et al.\ \citep{czarnecki2020real} propose the \emph{Game of Skill} hypothesis, under which game geometry resembles a spinning top: the vertical axis represents transitive strength, while horizontal width represents non-transitive strategic diversity.
This geometry is narrow near very weak and very strong strategies and wider at intermediate strengths.
They establish the existence of long cycles in a broad class of sequential games and report evidence for the spinning-top geometry in empirical approximations of nine real-world games, including board games and StarCraft II.

Our layered RPS construction, with layer widths $(1,3,1)$, provides a minimal illustration of this geometry.
It demonstrates how greedy best-response selection may spend multiple iterations resolving intermediate non-transitive interactions before discovering a compact equilibrium support.
This empirical spinning-top example further motivates exploring alternative action selection criteria that account for the long-term impact of newly added actions on subsequent iterations, rather than focusing solely on immediate payoff improvements.

\section{Strategy Admission as a Decision-Making Problem}

From the lens of linear optimization, the DO algorithm is a form of column generation (CG)~\cite{dantzig1960decomposition}.
Specifically, the best-response oracle for the row player is the pricing problem that identifies variables with positive reduced costs, while the best-response oracle for the column player identifies violated constraints.
Similar to the classical DO algorithm, traditional CG methods greedily select columns based on their immediate improvement to the current restricted problem, without accounting for their long-term impact on subsequent iterations.

Recently, reinforcement learning (RL) has been explored for predictive column generation, where learned policies select columns based on their potential long-term computational value rather than solely on immediate reduced-cost improvements.
Representative approaches include RL-CG~\citep{chi2022deep}, learning-based multi-column generation~\citep{yuan2024reinforcement}, and PPO-CG~\citep{ppocg}, which employ RL-based column selection strategies for combinatorial optimization problems, including cutting stock, vehicle routing, and graph coloring.

Motivated by these developments, we propose Predictive Double Oracle (Predictive-DO), which formulates strategy admission in DO as a Markov decision process (MDP), where a learned \predictor{} policy determines which candidate strategies to introduce into the restricted game at each iteration.
Unlike existing RL-based CG approaches, we develop an asymmetric-information proximal policy optimization (PPO) architecture:
a critic with access to the full payoff matrix evaluates the long-term value of restricted-game states, while the actor learns to select strategies using only local information from the current restricted game.
This asymmetric architecture provides flexibility under different information settings, i.e. when global game information is available, the critic can be exploited for warm-starting the initial restricted game; otherwise, the actor can operate solely on local information.
Beyond accelerating DO convergence, this design provides a potential pathway toward extending predictive strategy selection to settings such as policy-space response oracles (PSRO), where the full game payoff matrix is generally unavailable.

\subsection{Contextual MDP Formulation}
\label{sec:contextual_mdp}

We formulate the strategy admission process as a finite-horizon contextual MDP, defined by the tuple
$\mathcal M(A)=(\mathcal S,\mathcal A,P,r,H)$,
where the payoff matrix $A\in\mathbb R^{m\times n}$ serves as the context.
The MDP models the sequential decision of which strategies to admit into the restricted game, with the objective of minimizing the number of DO iterations required to reach a Nash equilibrium of the full game.
We specify each component below.

\paragraph{State space.}
The state at iteration $t$ is
\begin{equation}
    s_t=(I_t,J_t)\in\mathcal S,
\end{equation}
where $I_t\subseteq[m]$ and $J_t\subseteq[n]$ denote the sets of row and column strategies currently included in the restricted game.
Given the context $A$, the restricted game $A_{s_t} = A_{I_t,J_t}$ uniquely determines the equilibrium value and, under a deterministic equilibrium selection rule, the equilibrium strategies $(x_t,y_t)$.
We assume deterministic tie-breaking in the equilibrium solver and best-response oracles.
An additional \emph{absorbing state} $s_\dagger$ represents termination.

\paragraph{Action space.}
At each nonterminal state $s_t$, let $(x_t,y_t)$ be a Nash equilibrium of the current restricted game, with value $v_t$.
Let $U_t=\max_i(Ay_t)_i$ and $L_t=\min_j(x_t^\top A)_j$ denote the full-game best-response values.
We write $\bar I_t=[m]\setminus I_t$ and $\bar J_t=[n]\setminus J_t$ for the currently excluded strategies.
The candidate sets are
\begin{subequations}\label{eq:topk_candidates}
\begin{align}
    \mathcal B_t^r
    &=
    \begin{cases}
        \operatorname{TopK}_{i\in \bar I_t}(Ay_t)_i\cup\{\varnothing\}, ~\qquad & |I_t|<m,\\
        \{\varnothing\}, & \text{otherwise},
    \end{cases}
    \label{eq:topk_row}\\
    \mathcal B_t^c
    &=
    \begin{cases}
        \operatorname{BottomK}_{j\in \bar J_t}(x_t^\top A)_j\cup\{\varnothing\}, & |J_t|<n,\\
        \{\varnothing\}, & \text{otherwise}.
    \end{cases}
    \label{eq:topk_col}
\end{align}
\end{subequations}
Here, $\operatorname{TopK}$ returns the indices of up to $K$ unselected strategies with the highest expected payoffs against $y_t$, and $\operatorname{BottomK}$ is defined analogously for the lowest expected payoffs against $x_t$.
We use $K=3$ in our experiments.
%
%
If its strategy set is exhausted, only $\varnothing$ is available.

The \predictor{}'s action space is given by the Cartesian product, without the action in which neither player admits a strategy:
\begin{equation}
\label{eqn:predictor-action-set}
    \mathcal A(s_t;A)=(\mathcal B_t^r\times\mathcal B_t^c)\setminus\{(\varnothing,\varnothing)\}.
\end{equation}
Each action $a_t=(i_t,j_t)$ admits the selected strategies, with $\varnothing$ leaving the corresponding restricted set unchanged.
Note that this action space admits the standard DO trajectory, with consistent tie-breaking.

\paragraph{Transition kernel.}
With fixed deterministic rules for restricted-equilibrium selection, top-$K$ candidate construction, and tie-breaking, the transition is deterministic given $(s_t,a_t,A)$.
Specifically, for an action $a_t=(i_t,j_t)$, the updated restricted strategy sets are
$I_{t+1}=I_t\cup\{i_t\}$ and $J_{t+1}=J_t\cup\{j_t\}$,
where adding $\varnothing$ leaves the corresponding set unchanged.
Recall the duality gap associated with the restricted equilibrium
\begin{equation}
    g(s_t;A)
    =
    \max_{i\in[m]}(Ay_t)_i
    -
    \min_{j\in[n]}(x_t^\top A)_j.
    \label{eq:Predictive DO_gap}
\end{equation}
A zero duality gap certifies that the restricted equilibrium is also a Nash equilibrium of the full game.
Accordingly, when $g(s_t;A)=0$, the process transitions to the absorbing terminal state $s_\dagger$, with
$P(s_\dagger| s_t,a_t;A)=1$.
Otherwise, the next state is $s_{t+1}=(I_{t+1},J_{t+1})$ with probability one.
The terminal state is absorbing, i.e.,
$P(s_\dagger| s_\dagger;A)=1$.

\paragraph{Reward function.}
We define the reward for each strategy admission as
\begin{equation}
    r(s_t,a_t, s_{t+1};A)
    = \left \{
    \begin{array}{ll}
    0     &  \text{if } s_t = s_{\dagger},\\
    g(s_t;A)-g(s_{t+1};A)-\lambda \quad     & \text{otherwise,}
    \end{array}
    \right.
    \label{eq:Predictive DO_reward}
\end{equation}
where $\lambda=1$ penalizes each strategy admission step.
The reward associated with the absorbing terminal transition is zero.

For an undiscounted trajectory that reaches zero duality gap after $T$ admissions, the cumulative reward telescopes:
\begin{align}
    \sum_{t=0}^{T-1}r(s_t,a_t,s_{t+1};A)
    &=
    g(s_0;A)-g(s_T;A)-\lambda T \nonumber\\
    &=g(s_0;A)-\lambda T.
    \label{eq:Predictive DO_return}
\end{align}
Since the initial duality gap is independent of the \predictor{} policy, maximizing the expected cumulative reward is equivalent to minimizing the expected number of strategy admission steps until convergence.
Consequently, the magnitude of $\lambda$ does not affect the optimal policy as long as $\lambda>0$.
Nevertheless, the duality-gap reduction provides intermediate reward signals that can facilitate policy learning, even though it does not affect the optimal policy under the undiscounted objective.

\paragraph{Horizon and objective.}
At every nonterminal state, at least one player must admit a previously unselected strategy, enforced by the action space in~\eqref{eqn:predictor-action-set}, and admitted strategies are never removed.
Consequently, the number of admission steps before termination is bounded by
\begin{equation}
    H=(m-|I_0|)+(n-|J_0|),
    \label{eq:Predictive DO_horizon}
\end{equation}
where $(I_0,J_0)$ is the initial restricted game.
A player with no improving response may become active again after the opponent's strategy set expands, so the two players need not exhaust their remaining strategies in parallel.

The resulting contextual MDP is finite-horizon and undiscounted.
Our objective is to learn a context-dependent policy
$\pi(a_t | s_t;A)$ that maximizes
\begin{equation}
    \max_\pi\;
    \mathbb E_{A\sim\mathcal D}
    \left[
        \mathbb E_\pi
        \left[
            \sum_{t=0}^{H}r(s_t,a_t, s_{t+1};A)
            \,\middle|\, A
        \right]
    \right],
    \label{eq:Predictive DO_objective}
\end{equation}
where $\mathcal D$ denotes the distribution of game payoff matrices.
Equivalently, the policy minimizes the expected number of DO iterations required to obtain a zero-duality-gap equilibrium.

\subsection{Convergence and Optimality Guarantees}
We first establish that the admission rules guarantee convergence independently of the policy's optimality or information access.

\begin{lemma}[Policy-agnostic convergence]\label{lem:Predictive DO_convergence}
    Consider a finite zero-sum matrix game $A\in\mathbb R^{m\times n}$ with nonempty initial strategy sets $(I_0,J_0)$.
    Every admissible policy under the action space~\eqref{eqn:predictor-action-set} reaches a Nash equilibrium within
    \begin{equation}
        H=(m-|I_0|)+(n-|J_0|)
    \end{equation}
    strategy-admission steps.
\end{lemma}

\begin{proof}
The proof follows directly by showing that every nonterminating iteration adds at least one previously excluded strategy, ensuring finite termination, and that the termination condition $U_t-L_t=0$ guarantees a Nash equilibrium of the full game.
The complete proof is provided in Appendix~\ref{app:proof_lemma_Predictive DO_convergence}.
\end{proof}

\begin{remark}
    This guarantee follows from the action space construction and transition rules rather than the optimality of the admission policy.
    Every nonterminal action must add at least one previously unselected strategy, ensuring finite progress toward a full-game equilibrium.
    Consequently, the result also holds for suboptimal policies and policies with restricted observations, provided their actions are admissible throughout the trajectory.
\end{remark}

Next, we compare the performance of an optimal \predictor{} policy $\pi^\star(a_t|s_t;A)$ with that of standard DO. 
Let $\tau_\pi(A)$ denote the number of admission steps before termination under policy $\pi$, and let $\tau_{\mathrm{DO}}(A)$ denote the corresponding number for standard DO.

\begin{lemma}[Strategy Admission Optimality]
\label{lem:Predictive DO_do_comparison}
    Let $\pi^\star$ be an optimal policy for the fully observable contextual MDP defined
    in~\eqref{eq:Predictive DO_objective}, with $\lambda>0$.
    Then, with probability one for $A\sim\mathcal D$,
    \begin{equation}
        \tau_{\pi^\star}(A)\leq\tau_{\mathrm{DO}}(A).
    \end{equation}
\end{lemma}

\begin{proof}
By the telescoping reward structure, one can show that maximizing cumulative reward is equivalent to minimizing the number of DO iterations.
Since standard DO is an admissible policy under our formulation, the optimal policy requires no more iterations than standard DO.
The complete proof is provided in Appendix~\ref{app:proof_lemma_Predictive DO_comparison}.
\end{proof}

Lemma~\ref{lem:Predictive DO_do_comparison} establishes a performance guarantee for an optimal policy in the fully observable and deterministic formulation.
For practical considerations, we next develop a PPO-based learning algorithm that operates on local observations and evaluate its performance empirically.

\section{Predictive Double Oracle}
\label{sec:Predictive DO}

The contextual MDP formulation requires learning a \predictor{} policy that adapts to both the current restricted game and the underlying game context $A$.
To achieve generalization across different games, we train the \predictor{} policy using Proximal Policy Optimization (PPO).

In practice, the global context (i.e., the full payoff matrix) may not be available during strategy generation, particularly in applications such as Policy Space Response Oracles (PSRO).
Instead, the \predictor{} must operate using locally available information associated with the current restricted game and candidate strategies.
Nevertheless, global context can be made available during offline training, particularly when training on smaller, fully specified games.
Motivated by this information asymmetry, we adopt an \emph{asymmetric actor-critic architecture}, in which the critic receives global context during training, while the actor operates using only local context.
This design allows the policy to benefit from privileged information during training, while the actor can operate without such information at deployment.

When the full payoff matrix is available at deployment, the critic can additionally be used to choose the initial restricted game (Section~\ref{subsec:global_critic}).
We therefore evaluate two variants that share the same actor.
\emph{Local Predictive-DO} uses only the actor at deployment and starts from the same initial restricted game as DO. In contrast, \emph{Global Predictive-DO} uses a critic that also observes payoff statistics of every strategy, and uses this critic to select the initial restricted game.

To exploit the invariance to strategy relabeling, we employ a graph neural network (GNN) architecture that operates on a \emph{best-response graph representation} that encodes strategic relationships between strategies.
The resulting graph-based architecture is designed to preserve permutation equivariance under strategy relabeling and support generalization across games with different numbers of strategies.

\subsection{Best-Response Graph Representation}
\label{subsec:br_graph}

A fundamental challenge in learning a strategy-selection policy is that strategy labels are arbitrary, and the number of available strategies may vary across games.
A desirable \predictor{} should therefore be equivariant to strategy relabeling and capable of processing payoff matrices of different dimensions.

\begin{figure}[t]
    \centering
    \hspace{+0.7in}  \includegraphics[width=0.6\linewidth]{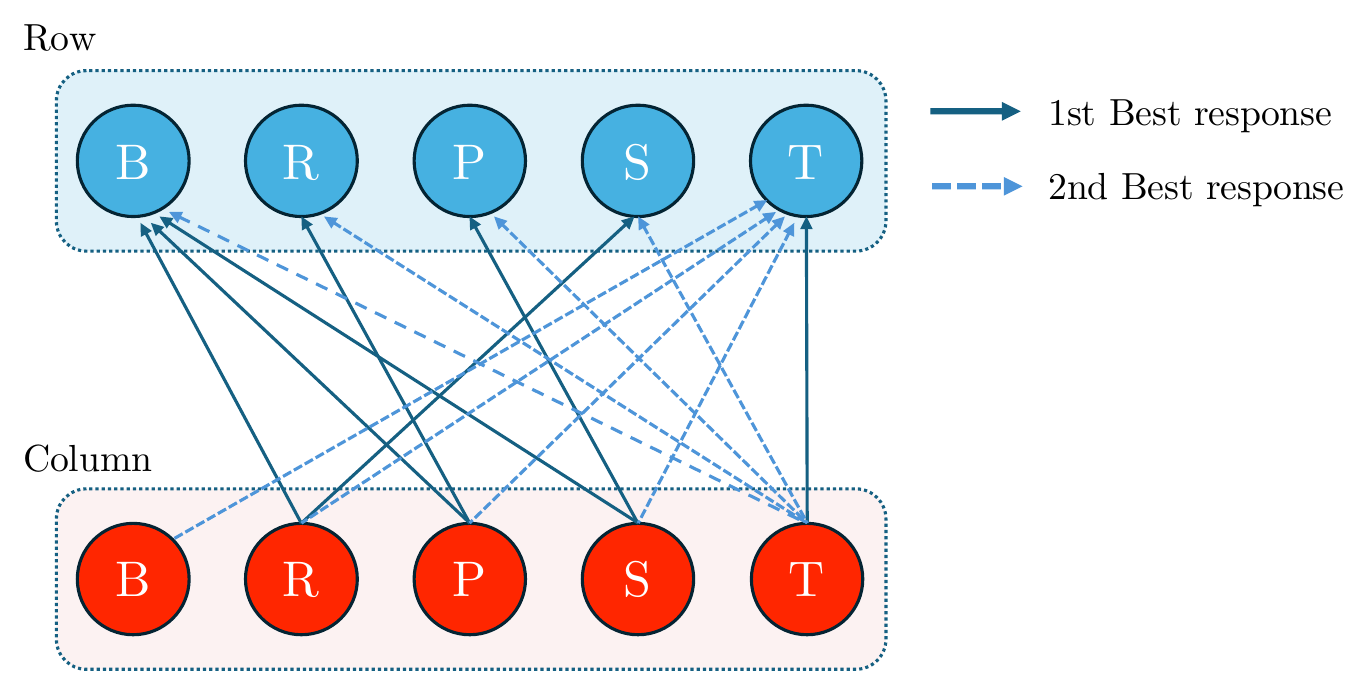}
    \caption{Top-$2$ best-response graph for the layered RPS game. For clarity, only the row player's best-response edges are shown.}
    \label{fig:br-graph}
\end{figure}

To address these challenges, we introduce a \emph{top-$P$ best-response graph} (BR graph), represented as a directed, edge-colored bipartite graph whose nodes correspond to the strategies of the two players and whose edges encode their top-$P$ best-response relationships.
Let $I$ and $J$ denote the row and column strategy sets under consideration, respectively.
We define
\begin{equation}
    \mathcal G_P(I,J;A)=(I,J,\mathcal E_P),
\end{equation}
where $\mathcal E_P$ contains directed edges connecting strategies across the two partitions, with $P$ colors indicating their best-response rankings.
Specifically, for each row strategy $i\in I$, we identify the top-$P$ column strategies in $J$ that minimize the payoff $A_{ij}$.
If column strategy $j\in J$ is the $p$-th best response to row strategy $i$, we add a directed edge $(j,i)$ with color $p$.
Ties are broken by strategy index, so each strategy has exactly $\min(p,|J|)$ such edges.
The best-response edges for the row player are defined analogously.
The resulting graph captures the strategic relationships between the strategies of the two players.
Figure~\ref{fig:br-graph} illustrates the top-$2$ best-response graph for the layered RPS game. 
We use $P=3$ in our experiments.

\paragraph{Actor's BR  graph.}
The actor observes only the restricted game and a small set of candidate strategies.
At iteration $t$, the candidate sets $\mathcal C_t^r\subseteq\bar I_t$ and $\mathcal C_t^c\subseteq\bar J_t$ contain the $K$ best responses of each player from Section~\ref{sec:contextual_mdp}, augmented with $K_{\mathrm{rand}}=3$ strategies sampled uniformly from the remaining excluded strategies of that player.%
\footnote{
Every random candidate is also an excluded strategy, thus the convergence argument of Lemma~\ref{lem:Predictive DO_convergence} applies unchanged.
}
The actor's nodes are the included and candidate strategies,
\begin{equation}
    \mathcal S_t^r=I_t\cup\mathcal C_t^r,\qquad \mathcal S_t^c=J_t\cup\mathcal C_t^c,
\end{equation}
and its edges are those of the best-response graph over these nodes,
\begin{equation}
    \mathcal G_t^{\actor}=\mathcal G_P(\mathcal S_t^r,\mathcal S_t^c;A),
\end{equation}
with best-response ranks computed within $\mathcal S_t^r\cup\mathcal S_t^c$.
Note that the actor's graph alone captures only best-response ranks, but not payoff values.

\paragraph{Critic's BR graph.}
Unlike the actor, the critic observes the full payoff matrix.
Its graph is the complete bipartite graph $\mathcal G^{\critic}$ between all row strategies $[m]$ and all column strategies $[n]$, in which the edge between $i$ and $j$ carries the payoff $A_{ij}$ as an edge weight:
\begin{equation}
    \label{eqn:critic-BR-graph}
    \mathcal G_t^{\critic}=\mathcal G_P([m], [n];A).
\end{equation}

\subsection{Strategy and Context Features}
\label{subsec:node_features}

To encode detailed strategy information, we let each  strategy node $i$ in the BR graph carry a feature vector. 
In the sequel, we use $z^{\actor}_i$ and $z^{\critic}_i$ to denote the node feature vectors used by the actor and critic networks, respectively.
Besides these strategy node features, each network receives additional context feature vectors, that describe the restricted game and/or the entire game.

\paragraph{Actor features.}
Each node $i\in\mathcal S_t^r\cup\mathcal S_t^c$ of the actor's BR graph is described by a feature vector $z^{\actor}_i\in\mathbb R^6$, all of which are computable from the restricted game and the oracle's output:
\begin{enumerate}
    \item two binary indicators marking a row or a column strategy;
    \item one binary indicator marking whether the strategy $i$ is included in the restricted game;
    \item the scalar probability mass of strategy $i$ in the restricted equilibrium, i.e., $[x_t]_i$ for a row strategy or $[y_t]_i$ for a column strategy;
    \item one binary indicator marking whether $i$ is one of its player's $K$ best-response candidates;
    \item the normalized best-response rank $(K-q+1)/K$, if $i$ is the $q$-th of the top-$K$ candidates, and $0$ otherwise.
\end{enumerate}
Aside from the node features, the actor additionally takes the current duality gap $g_t$ as its context feature. 

Under this construction, the actor encodes the state information $s_t=(I_t,J_t)$ in three ways: through its BR graph, through the node features of inclusion indicators and equilibrium masses, and through the duality gap $g_t$.

\paragraph{Critic features.}
The critic operates on the BR graph $\mathcal G^{\critic}$ defined in~\eqref{eqn:critic-BR-graph}.
The critic uses three strategy-level features and 13 payoff statistics to describe each strategy. 
Specifically, for a row strategy $i$, the payoff statistics are computed based the payoffs $\{A_{ij}:j\in[n]\}$ against all column strategies. 
The resulting strategy feature $z_i^\critic \in \mathbb{R}^{16}$ is given by:

\noindent
\textit{strategy-level features}
\begin{enumerate}[leftmargin=2em]
    \item whether $i\in I_t$,
    \item its restricted-equilibrium probability $[x_t]_i$, and
    \item its relative payoff $(Ay_t)_i-v_t$ against the opponent's restricted equilibrium.
\end{enumerate}

\noindent
\textit{payoff statistics}
\begin{enumerate}[leftmargin=2em]
    \setcounter{enumi}{3}
    \item the mean and maximum payoff,
    \item the 10th, 25th, 50th, 75th, and 90th payoff percentiles,
    \item the fractions of column strategies yielding a positive and a negative payoff,
    \item the mean payoff against the strongest and against the weakest quarter of column strategies, where a column strategy's strength is its own mean payoff, and
    \item the normalized ranks in $(0,1)$ of the strategy's mean payoff and of its minimum payoff among all row strategies.
\end{enumerate}
The features of a column strategy $j\in[n]$ are defined analogously, with relative payoff $v_t-(x_t^\top A)_j$, so that a positive relative payoff indicates an improvement for the corresponding player, and with statistics computed from the column player's payoffs $\{-A_{ij}:i\in[m]\}$.

The critic also receives the context input
\begin{equation}
    \xi^\critic_t=\left(v_t,\;g_t,\;\tfrac{|I_t|}{m},\;\tfrac{|J_t|}{n},\;\tfrac{m}{m_0},\;\tfrac{n}{n_0}\right),
\end{equation}
which includes the restricted-game value, the duality gap, the fractions of included strategies, and the normalized game size, where $m_0=n_0$ is the expected maximum size of the games.

\begin{table}[b]
\centering
\caption{Inputs of the actor and the two critics. A check mark indicates that the input is used.}
\label{tab:inputs}
\small
\begin{tabular}{llccc}
\toprule
 & Input & Actor & Critic \\
\midrule
BR Graph & Nodes & $\mathcal S_t^r\cup\mathcal S_t^c$ & $[m]\cup[n]$ \\
 & Edges & best-response ranks & payoffs $A_{ij}$ \\
\midrule
Node features & Player indicator & \checkmark & \\
 & Inclusion in the restricted game & \checkmark  & \checkmark \\
 & Restricted-equilibrium probability & \checkmark  & \checkmark \\
 & Best-response indicator and rank & \checkmark & \\
 & Relative payoff & & \checkmark  \\
 & $13$ payoff statistics & & \checkmark \\
\midrule
Context & Duality gap $g_t$ & \checkmark  & \checkmark \\
 & Value, included fractions, game size &  & \checkmark \\
\bottomrule
\end{tabular}
\end{table}

\subsection{Graph Neural Network Encoders}
\label{subsec:gnn}

The actor and the critic each encode strategy features with a graph neural network (GNN) under their given BR graphs. 
In this section, we use the mean aggregation operator, $\operatorname{AGG}(X)=\frac{1}{|X|}\sum_{x\in X}x$, with $\operatorname{AGG}(\varnothing)=0$, and $L$ message-passing layers.

\paragraph{Actor encoder.}
The $P$ edge colors of $\mathcal G_t^{\actor}$ define $P$ message-passing channels, one per best-response rank.
Let $\mathcal N_p(i)$ denote the neighbors of node $i$ connected by edges of color $p$.
Starting from the node features, $h^{\actor,(0)}_i=z^{\actor}_i$, each layer $\ell \in \{0, \ldots,L-1\}$ updates 
\begin{equation}
    h^{\actor,(\ell+1)}_i=\sigma\Big(W_{0}^{\actor, (\ell)}h^{\actor, (\ell)}_i\!+\!\sum_{p=1}^{P}W_{k}^{\actor, (\ell)}\operatorname{AGG}\big(\{h^{\actor, (\ell)}_j:j\in\mathcal N_k(i)\}\big)+b^{\actor, (\ell)}\Big).
\end{equation}

\paragraph{Critic encoder.}
In $\mathcal G^{\critic}$, every row strategy is connected to every column strategy, and messages are weighted by the payoffs.
Starting from $h^{\critic,(0)}_i=z^{\critic}_i$, each layer updates a row strategy $i$ as
\begin{equation}
    h^{\critic,(\ell+1)}_i=\sigma\Big(W_0^{\critic, (\ell)}h^{\critic, (\ell)}_i \!+\!\sum_{\kappa=0}^{2}W_{s+1}^{\critic, (\ell)}\operatorname{AGG}\big(\{(A_{ij})^{\kappa}\,h^{\critic,(\ell)}_j\!\!:j\in[n]\}\big)\!+\!b^{\critic, (\ell)}\Big),
\end{equation}
and column strategies are updated analogously.
Unlike the actor's encoder, which sees only best-response ranks, the critic's encoder uses the payoff values themselves.

In both encoders, $W^\actor$ and $W^\critic$ are learnable weight matrices, $b^\actor$ and $b^\critic$ are bias vectors, and $\sigma$ is a nonlinear activation function.
Since both encoders share their parameters across nodes and aggregate through means, their embeddings are equivariant to strategy relabeling and apply to games of any size.

We write $h^{\actor}_i$ and $h^{\critic}_i$ for the final embeddings after $L$ layers of GNN, and $h_X=\{h_i:i\in X\}$ for the embeddings of the nodes within the set of $X$.

\subsection{Predictor Actor}
\label{subsec:predictor_actor}

The actor selects the strategies to admit from the candidate sets $\mathcal C_t^r$ and $\mathcal C_t^c$ (Section~\ref{subsec:node_features}), using only the embeddings $h^{\actor}_i$ of its encoder and the duality gap $g_t$.
It first summarizes the graph in a context vector
\begin{equation}
    c^\actor_t=\operatorname{MLP}^{\mathrm{ctx}}_\theta\Big(\operatorname{AGG}(h^{\actor}_{I_t}),\,\operatorname{AGG}(h^{\actor}_{\mathcal C_t^r}),\,\operatorname{AGG}(h^{\actor}_{J_t}),\,\operatorname{AGG}(h^{\actor}_{\mathcal C_t^c}),\,g_t\Big).
\end{equation}
It then scores each candidate from its embedding and this context, selecting the row strategy first and the column strategy conditioned on that choice, 
\begin{subequations}
\begin{align}
    \eta_i^r&=\operatorname{MLP}_\theta^r\big([h^{\actor}_i;c_t]\big),\quad i\in\mathcal C_t^r,\\
    \eta_j^c&=\operatorname{MLP}_\theta^c\big([h^{\actor}_j;c_t;h^{\actor}_{i_t}]\big),\quad j\in\mathcal C_t^c,
\end{align}
\end{subequations}
where $h^{\actor}_{i_t}$ is the GNN embedding of the selected row strategy, or zero if the row player passes.
Each player's prediction head also assigns a score to the no-addition option $\varnothing$ based on the context.
The scores are then normalized via a softmax to obtain a probability distribution over the candidate strategies and $\varnothing$.
To exclude the action $(\varnothing,\varnothing)$ in~\eqref{eqn:predictor-action-set}, the row player may choose $\varnothing$ only if $\mathcal C_t^c$ is nonempty, and the column player only if $i_t\neq\varnothing$.
The resulting policy factorizes as
\begin{equation}
    \pi_\theta(a_t| s_t)=\pi_\theta^r(i_t| s_t)\,\pi_\theta^c(j_t| s_t,i_t),
    \label{eq:actor}
\end{equation}
where $\theta$ denotes all parameters of the actor, including its encoder.

\subsection{Critic}
\label{subsec:global_critic}

The critic estimates the expected return of the current \predictor{} policy from the embeddings $h^{\critic}_i$ of its GNN encoder (Section~\ref{subsec:gnn}).
It pools the embeddings of the included and excluded strategies of each player and maps them, together with the graph-level input $\xi^\critic_t$, to a value estimate,
\begin{equation}
    V_\phi(s_t;A)=\operatorname{MLP}_\phi\Big(\operatorname{AGG}(h^{\critic}_{I_t}),\,\operatorname{AGG}(h^{\critic}_{\bar I_t}),\,\operatorname{AGG}(h^{\critic}_{J_t}),\,\operatorname{AGG}(h^{\critic}_{\bar J_t}),\,\xi^\critic_t\Big),
\end{equation}
where $\phi$ denotes all parameters of the critic, including its encoder.
The critic is trained to approximate the expected undiscounted return under the current \predictor{} policy,
\begin{equation}
    V_\phi(s_t;A)\approx\mathbb E_{\pi_\theta}\left[\sum_{\tau=t}^{T-1}r(s_\tau,a_\tau,s_{\tau+1};A)\,\middle|\, s_t,A\right],
\end{equation}
where $r$ is the reward~\eqref{eq:Predictive DO_reward} and $T$ is the number of admission steps until termination.

\paragraph{Warm-starting strategy selection.}
The critic also provides a natural mechanism for warm-starting by selecting a favorable initial restricted game.
Given a collection of candidate initial strategy pairs, global Predictive-DO evaluates their initial states with $V_\phi(s_0;A)$ and starts from the pair with the highest predicted return, that is, the fewest predicted iterations.
This guides the initialization of DO without simulating any DO iterations.

\begin{figure}[t]
    \centering
    \includegraphics[width=0.95\linewidth]{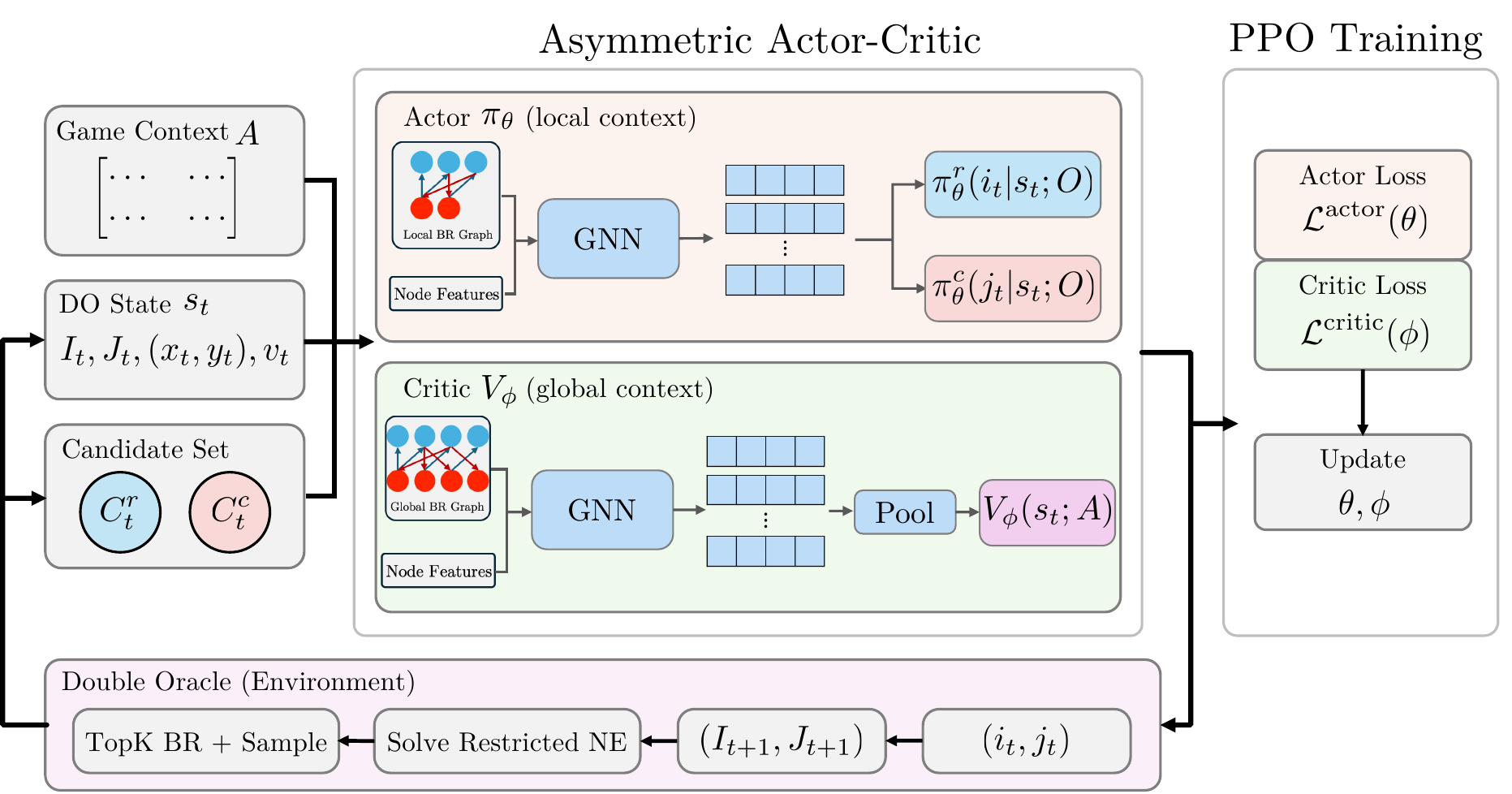}
    \caption{Overview of the proposed Predictive-DO architecture.
    The actor observes only the restricted game and the candidate strategies, which enables deployment without access to the full payoff matrix.}
    \label{fig:placeholder}
\end{figure}

\subsection{PPO Training}
\label{subsec:ppo_training}

We jointly train the \predictor{} actor and its critic using Proximal Policy Optimization (PPO)~\cite{schulman2017proximal}.
During training, the actor selects strategies based on its available context, while the critic estimates the expected cumulative reward using the full game information.
We employ an undiscounted episodic objective, consistent with the goal of minimizing the number of DO iterations.

Given trajectories collected under the current policy $\pi_{\theta_{\mathrm{old}}}$, we optimize the clipped PPO objective
\begin{equation}
    \mathcal L^{\actor}(\theta)=\mathbb E_t\left[\min\left(\rho_t(\theta)\hat\Psi_t,\operatorname{clip}(\rho_t(\theta),1-\epsilon,1+\epsilon)\hat\Psi_t\right)+c_{\mathrm{ent}}\,\mathcal H\big(\pi_\theta(\cdot| s_t)\big)\right],
\end{equation}
where $\rho_t(\theta)=\pi_\theta(a_t| s_t)/\pi_{\theta_{\mathrm{old}}}(a_t| s_t)$ is the policy probability ratio, $\hat\Psi_t=\hat G_t-V_\phi(s_t;A)$ is the estimated advantage with observed return $\hat G_t$, $\epsilon$ is the PPO clipping parameter, and $\mathcal H$ is the policy entropy with coefficient $c_{\mathrm{ent}}$.
The critic is trained by minimizing the value prediction error
\begin{equation}
    \mathcal L^{\critic}(\phi)=\mathbb E_t\left[\left(V_\phi(s_t;A)-\hat G_t\right)^2\right].
\end{equation}

The actor and critic are updated using the collected trajectories over multiple training epochs.
At deployment, the actor performs strategy selection without access to the full payoff matrix. The critic is used at deployment only by global Predictive-DO, to choose the initial restricted game.


\section{Experiments}

We evaluate Predictive-DO using \texttt{DO-Gym} across diverse classes of two-player zero-sum games.
Our experiments investigate three questions:
(i) whether Predictive-DO reduces the number of restricted-game solves needed to compute a Nash equilibrium,
(ii) whether learned policies transfer across different game classes, and
(iii) whether they generalize to larger strategy spaces.
We measure performance by the number of restricted-game solves required to reach an exact Nash equilibrium of the full game.


\subsection{DO-Gym}

We introduce \texttt{DO-Gym}, a standardized benchmark built on the Gymnasium environment interface~\cite{NEURIPS2025_d7ff1795} that implements the contextual MDP formulated in Section~\ref{sec:contextual_mdp}.
\texttt{DO-Gym} contains six classes of two-player zero-sum matrix games: Tic-Tac-Toe, Connect 4, Kuhn poker, layered rock-paper-scissors, and random matrix games.
These game classes exhibit diverse strategic structures, providing a common testbed for evaluating strategy admission policies.
Details of each game class are provided below.

\begin{itemize}[leftmargin=1em]
    \item \textbf{Tic-Tac-Toe}
    is a two-player board games with discrete strategy spaces.
    We follow the strategy sampling method proposed by~\citet{czarnecki2020real} to construct payoff matrix of size $680\times 680$.

    \item \textbf{Connect 4}
    is also a two-player game with discrete strategy spaces. 
    We similarly follow~\citet{czarnecki2020real} to create a payoff matrix of size $533\times 533$.
    
    \item \textbf{Kuhn Poker}
    is a simplified three-card poker game with one betting round.
    We enumerate all pure strategies to construct its full payoff matrix of size $1728\times 1728$.

    \item \textbf{Layered Rock-Paper-Scissors} is a structured game comprising multiple layers of cyclic, non-transitive strategies, with stronger layers dominating weaker ones.
    Payoff matrices can be generated directly at arbitrary game sizes.

    \item \textbf{Random Matrix Games}  are generated by independently sampling entries of the payoff matrix.
    They serve as a control class without explicitly imposed strategic structure and can also be used to introduce noise into training.
    Payoff matrices can be generated directly at arbitrary game sizes.

\end{itemize}

After constructing the full payoff matrices for each game class, we generate individual game instances by randomly selecting subsets of strategies for each player and extracting the corresponding submatrices.
This allows DO-Gym to generate games of varying sizes according to experimental requirements.


We use $288$ training, $96$ validation and $120$ test games per class. A mixture draws an equal share of its training games from each of its classes and is tested on the test games of every class. For the size experiments, we sample $128$, $256$ and $512$ strategies from the same full payoff matrices, so the larger games differ from the training games only in size.

\subsection{Benchmarks and Experimental Setup}

We evaluate two variants of Predictive-DO, both using the same actor architecture but differing in the initialization strategies.
The actor observes only the restricted game, the best responses to the current equilibrium, and three randomly sampled strategies per player.
%
%
%
Local Predictive-DO is initialized with the same strategy pair as standard double oracle, whereas global Predictive-DO starts with the strategy pair assigned the highest value by its critic.
We compare both variants against standard \emph{double oracle} (DO), which adds each player's best response to the current restricted equilibrium at every iteration.

We use $288$ training, $96$ validation, and $120$ test games per class, with $64$ strategies per player unless otherwise specified.
We consider three evaluation settings: (i) training on a single game class and testing on both seen and unseen classes, (ii) training on mixtures of game classes and evaluating cross-class transfer, and (iii) training on $64\times64$ games and testing on larger games with $128$, $256$, and $512$ strategies per player.
For mixture training, we sample equally from the constituent classes.
For size generalization, larger games are sampled from the same underlying full payoff matrices.


\subsection{Results}

\begin{figure}[t]
\centering
{\small
\textcolor[HTML]{B9B7B1}{\rule{0.9em}{0.9em}}~Double oracle\quad
\textcolor[HTML]{2FA39A}{\rule{0.9em}{0.9em}}~Local Predictive-DO\quad
\textcolor[HTML]{1C5CAB}{\rule{0.9em}{0.9em}}~Global Predictive-DO\par}
\medskip
\includegraphics[width=\linewidth]{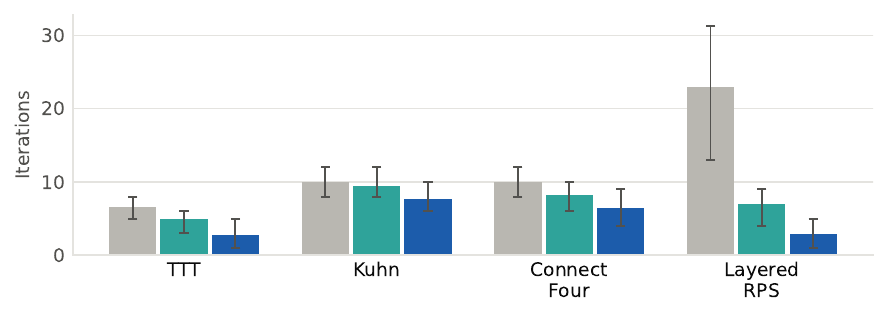}
\caption{Iterations needed to reach an exact Nash equilibrium for Predictive-DO trained and tested on each game class. Bars show the mean over the test games, and whiskers show the $25$th and $75$th percentiles.}
\label{fig:single}
\end{figure}

\begin{figure}[t]
\centering
{\small
\textcolor[HTML]{B9B7B1}{\rule{0.9em}{0.9em}}~Double oracle\quad
\textcolor[HTML]{4F8FE0}{\rule{0.9em}{0.9em}}~Trained on TTT + Kuhn + Connect 4\quad
\textcolor[HTML]{EB6834}{\rule{0.9em}{0.9em}}~Trained on TTT + Kuhn + Connect 4 + Random\par}
\medskip
\begin{subfigure}{0.49\linewidth}\includegraphics[width=\linewidth]{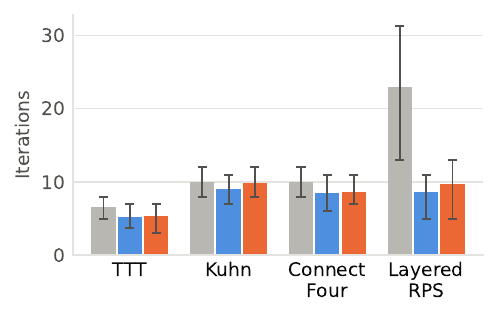}\caption{Local Predictive-DO}\end{subfigure}\hfill
\begin{subfigure}{0.49\linewidth}\includegraphics[width=\linewidth]{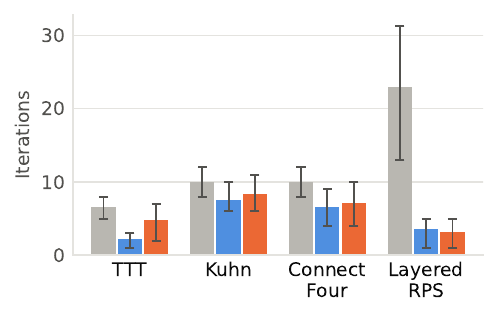}\caption{Global Predictive-DO}\end{subfigure}
\caption{Iterations needed to reach an exact Nash equilibrium for Predictive-DO trained on a mixture of game classes and tested on every class. Bars show the mean over the test games, and whiskers show the $25$th and $75$th percentiles. Adding random games to the training mixture increases the number of iterations on the structured classes.}
\label{fig:mixture}
\end{figure}

\begin{figure}[t]
\centering
{\small
\textcolor[HTML]{B9B7B1}{\rule{0.9em}{0.9em}}~Double oracle\quad
\textcolor[HTML]{2FA39A}{\rule{0.9em}{0.9em}}~Local Predictive-DO\quad
\textcolor[HTML]{1C5CAB}{\rule{0.9em}{0.9em}}~Global Predictive-DO\par}
\medskip
\begin{subfigure}{0.32\linewidth}\includegraphics[width=\linewidth]{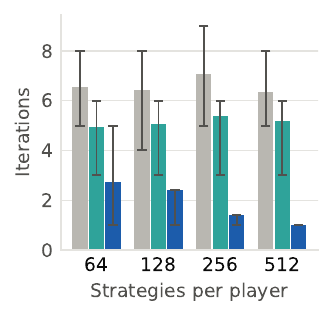}\caption{Tic-Tac-Toe}\end{subfigure}\hfill
\begin{subfigure}{0.32\linewidth}\includegraphics[width=\linewidth]{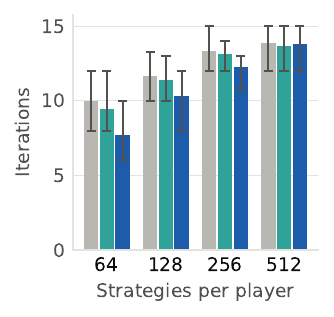}\caption{Kuhn poker}\end{subfigure}\hfill
\begin{subfigure}{0.32\linewidth}\includegraphics[width=\linewidth]{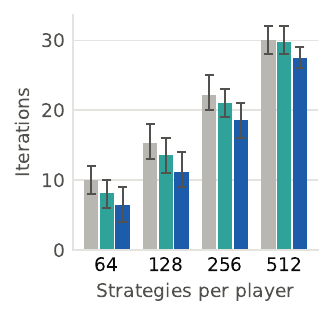}\caption{Connect 4}\end{subfigure}
\caption{Iterations needed to reach an exact Nash equilibrium for Predictive-DO trained on $64\times64$ games and tested on larger games of the same class. Bars show the mean over the test games, and whiskers show the $25$th and $75$th percentiles. The reduction relative to double oracle grows with size on Tic-Tac-Toe and shrinks on Kuhn poker and Connect 4.}
\label{fig:size}
\end{figure}

Figure~\ref{fig:single} reports models trained and tested on the same game class. Both variants of Predictive-DO need fewer iterations than double oracle on Tic-Tac-Toe, Kuhn poker, Connect 4 and layered rock-paper-scissors. The learned policies therefore identify states in which deviating from the best-response rule shortens the run. 

Global Predictive-DO needs fewer iterations than local Predictive-DO on every class. This improvement is primarily attributed to the critic-guided initialization, which selects a more favorable initial restricted game using global payoff information. In contrast, Local Predictive-DO starts from the same initial strategy pair as standard DO, making it the relevant comparison when the full payoff matrix is unavailable at deployment. It still improves on standard DO in four of the five classes.

Figure~\ref{fig:mixture} reports models trained on a mixture of Tic-Tac-Toe, Kuhn poker and Connect 4 and tested on all five classes, including layered rock-paper-scissors, which is not in the training mixture. A single model trained on the mixture reduces the number of iterations on each of its training classes, and it also performs well on the two classes outside the mixture.

We further evaluate the robustness of Predictive-DO by introducing randomly generated games into the training mixture, which adds noise to the training distribution without introducing learnable game structure. 
Although this increases the number of iterations required on structured games, Predictive-DO continues to outperform standard DO across all structured game classes and local Predictive-DO on Kuhn poker. 
For example, global Predictive-DO on Tic-Tac-Toe increases from $2.23$ to $4.81$ iterations, but remains below the $6.54$ iterations required by standard DO. These results demonstrate that Predictive-DO is relatively robust against noise in the training distribution.


Figure~\ref{fig:size} reports models trained on $64\times64$ games and tested on games with up to $512$ strategies per player. On Tic-Tac-Toe, the reduction relative to double oracle grows with the size of the game. On Kuhn poker and Connect 4, it shrinks, and on Kuhn poker it disappears at the largest size. A likely explanation is the size of the equilibrium support. Tic-Tac-Toe has a single strongest strategy, so its support stays small as the game grows, and both variants reach it quickly. On Kuhn poker and Connect 4, the support grows with the game, and both double oracle and Predictive-DO must add most of these strategies.


\section{Conclusion}
We proposed Predictive Double Oracle, a learning-based framework that formulates strategy admission in Double Oracle as a sequential decision-making problem.
Our approach employs a GNN-based asymmetric actor-critic architecture that exploits the intrinsic best-response structure of games, leveraging global information during training while requiring only local information at deployment.
The framework preserves the finite convergence guarantee of classical DO while enabling more efficient strategy expansion by replacing greedy best-response expansion with predictive strategy admission.
We tested Predictive-DO in DO-Gym, a new benchmark spanning diverse game classes, where we demonstrated that Predictive-DO reduces iteration counts, transfers across game classes, and generalizes to larger strategy spaces.

\bibliographystyle{plainnat}
\bibliography{references}

\newpage
\appendix

\section{Proof of Lemma~\ref{lem:Predictive DO_convergence}}
\label{app:proof_lemma_Predictive DO_convergence}

\begin{proof}
    For Predictive-DO, we replace the best-response expansion rule of regular DO with the admissible action space in \eqref{eq:topk_candidates}, and terminate when $U_t - L_t = 0$. 

    We first establish that Predictive-DO terminates at a Nash equilibrium. We begin by extending the restricted-game equilibrium strategies $x_t$ and $y_t$ to the full game by assigning zero probability to excluded strategies. Since
    \[
        L_t=\min_{j\in[n]}(x_t^\top A)_j
        \leq x_t^\top Ay_t=v_t
        \leq \max_{i\in[m]}(Ay_t)_i=U_t,
    \]
    we obtain $U_t=v_t=L_t$ at termination, since $U_t-L_t=0$. Thus, for any full-game mixed strategies $x\in\Delta_m$ and $y\in\Delta_n$,
    \[
        x^\top Ay_t\leq U_t=v_t=L_t\leq x_t^\top Ay.
    \]
    Neither player can improve its payoff by deviating unilaterally.
    Therefore, $(x_t,y_t)$ is a Nash equilibrium of the full game.
    
    To establish finite termination, suppose that the algorithm has not terminated at iteration $t$. Then
    \[
        U_t-L_t>0.
    \]
    Since $U_t\geq v_t\geq L_t$, at least one of
    \[
        U_t>v_t
        \qquad\text{or}\qquad
        L_t<v_t
    \]
    must hold.
    
    If $U_t>v_t$, an exact row best response cannot already belong to $I_t$, because restricted-game optimality gives
    \[
        (Ay_t)_i\leq v_t
        \qquad\text{for every }i\in I_t.
    \]
    Thus, there is at least one excluded row strategy.
    Similarly, if $L_t<v_t$, an exact column best response cannot already belong to $J_t$.
    Hence at least one player has an excluded strategy, so its candidate set contains at least one strategy and the action space~\eqref{eq:topk_candidates} is nonempty. Every candidate other than $\varnothing$ is an unselected strategy, and $(\varnothing,\varnothing)$ is excluded, so every admissible action adds at least one new strategy.
    
    Consequently, regardless of which admissible action the predictive oracle selects, every nonterminating iteration satisfies
    \[
        |I_{t+1}|+|J_{t+1}|
        \geq |I_t|+|J_t|+1.
    \]
    Since strategies are never removed and only
    \[
        H=(m-|I_0|)+(n-|J_0|)
    \]
    strategies are initially excluded, at most $H$ expansion steps can occur. If all strategies are included, the restricted game equals the full game, so its equilibrium satisfies $U_t=L_t$ and the algorithm terminates. Hence every admissible predictive policy reaches a full-game Nash equilibrium within $H$ expansion steps.
\end{proof}

\section{Proof of Lemma~\ref{lem:Predictive DO_do_comparison}}
\label{app:proof_lemma_Predictive DO_comparison}

\begin{proof}
    We first show that maximizing expected cumulative reward is
    equivalent to minimizing the expected number of admission steps.

    Let $\tau_\pi(A)$ denote the number of admission steps before
    termination under policy $\pi$. By
    Lemma~\ref{lem:Predictive DO_convergence}, $\tau_\pi(A)\leq H$, and the
    terminal duality gap is zero. The telescoping reward identity
    therefore gives
    \begin{equation*}
        \sum_{t=0}^{\tau_\pi(A)-1} r(s_t,a_t,s_{t+1};A)
        = g(s_0;A)-\lambda\tau_\pi(A).
    \end{equation*}
    Taking expectations over games and policy randomization yields
    \begin{align*}
        &\mathbb E_{A\sim\mathcal D}
        \left[
            \mathbb E_\pi
            \left[
                \sum_{t=0}^{\tau_\pi(A)-1}
                r(s_t,a_t,s_{t+1};A)
                \,\middle|\, A
            \right]
        \right]
        \\
        &\qquad=
        \mathbb E_{A\sim\mathcal D}[g(s_0;A)]
        -\lambda
        \mathbb E_{A\sim\mathcal D}
        \left[
            \mathbb E_\pi[\tau_\pi(A)| A]
        \right].
    \end{align*}
    The first term is independent of the policy, and $\lambda>0$.
    Thus, maximizing expected cumulative reward is equivalent to
    minimizing the expected number of admission steps.

    For each game $A$, let $d(A)$ denote the length of a shortest
    admissible trajectory from the prescribed initial state to
    zero duality gap. The standard DO trajectory is admissible
    under~\eqref{eq:topk_candidates}, with consistent tie-breaking.
    Therefore,
    \begin{equation*}
        d(A)\leq\tau_{\mathrm{DO}}(A).
    \end{equation*}

    Because the policy observes $A$ and transitions are
    deterministic, a policy can select a shortest remaining
    trajectory at each state, attaining $d(A)$ for each game.
    Every admissible trajectory has length at least $d(A)$.
    Consequently, optimality of $\pi^\star$ implies
    \begin{equation*}
        \mathbb E_{A\sim\mathcal D}
        \left[
            \mathbb E_{\pi^\star}
            \left[
                \tau_{\pi^\star}(A)-d(A)
                \,\middle|\, A
            \right]
        \right]=0.
    \end{equation*}
    Since $\tau_{\pi^\star}(A)-d(A)$ is nonnegative, it equals
    zero almost surely. Hence, for $\mathcal D$-almost every $A$,
    \begin{equation*}
        \tau_{\pi^\star}(A)
        =d(A)
        \leq\tau_{\mathrm{DO}}(A)
    \end{equation*}
    almost surely with respect to policy randomization.
\end{proof}

\newpage
\section{Additional Tables for Experiments}

\begin{table}[H]
\centering
\small
\setlength{\tabcolsep}{4pt}
\begin{adjustbox}{max width=\textwidth}
\begin{tabular}{lcccc}
\toprule
Method & TTT & Kuhn & Connect 4 & Layered RPS \\
\midrule
Double oracle & $6.54^{+0.41}_{-0.39}$ & $9.97^{+0.38}_{-0.40}$ & $9.97^{+0.47}_{-0.48}$ & $22.96^{+1.98}_{-1.95}$ \\
\midrule
\multicolumn{5}{l}{\emph{Trained on Tic-Tac-Toe}} \\
\quad Predictive DO (local) & $4.94^{+0.35}_{-0.34}$ & \textcolor{gray}{$9.71^{+0.42}_{-0.44}$} & \textcolor{gray}{$8.50^{+0.47}_{-0.46}$} & \textcolor{gray}{$\mathbf{7.76}^{+0.66}_{-0.63}$} \\
\quad Predictive DO (global) & $\mathbf{2.73}^{+0.40}_{-0.38}$ & \textcolor{gray}{$\mathbf{9.53}^{+0.45}_{-0.47}$} & \textcolor{gray}{$\mathbf{7.63}^{+0.51}_{-0.50}$} & \textcolor{gray}{$10.60^{+0.84}_{-0.83}$} \\
\midrule
\multicolumn{5}{l}{\emph{Trained on Kuhn poker}} \\
\quad Predictive DO (local) & \textcolor{gray}{$5.39^{+0.34}_{-0.33}$} & $9.47^{+0.38}_{-0.40}$ & \textcolor{gray}{$8.54^{+0.45}_{-0.46}$} & \textcolor{gray}{$9.01^{+0.75}_{-0.73}$} \\
\quad Predictive DO (global) & \textcolor{gray}{$\mathbf{2.50}^{+0.39}_{-0.36}$} & $\mathbf{7.70}^{+0.48}_{-0.49}$ & \textcolor{gray}{$\mathbf{7.01}^{+0.53}_{-0.52}$} & \textcolor{gray}{$\mathbf{8.55}^{+1.01}_{-1.02}$} \\
\midrule
\multicolumn{5}{l}{\emph{Trained on Connect Four}} \\
\quad Predictive DO (local) & \textcolor{gray}{$4.83^{+0.32}_{-0.31}$} & \textcolor{gray}{$9.35^{+0.38}_{-0.41}$} & $8.19^{+0.43}_{-0.42}$ & \textcolor{gray}{$7.58^{+0.63}_{-0.60}$} \\
\quad Predictive DO (global) & \textcolor{gray}{$\mathbf{2.18}^{+0.31}_{-0.29}$} & \textcolor{gray}{$\mathbf{7.45}^{+0.43}_{-0.45}$} & $\mathbf{6.42}^{+0.47}_{-0.47}$ & \textcolor{gray}{$\mathbf{4.40}^{+0.55}_{-0.51}$} \\
\midrule
\multicolumn{5}{l}{\emph{Trained on Layered RPS}} \\
\quad Predictive DO (local) & \textcolor{gray}{$7.94^{+0.72}_{-0.67}$} & \textcolor{gray}{$15.44^{+0.65}_{-0.69}$} & \textcolor{gray}{$13.34^{+0.68}_{-0.68}$} & $6.97^{+0.62}_{-0.58}$ \\
\quad Predictive DO (global) & \textcolor{gray}{$\mathbf{6.80}^{+0.69}_{-0.67}$} & \textcolor{gray}{$\mathbf{14.42}^{+0.78}_{-0.79}$} & \textcolor{gray}{$\mathbf{12.34}^{+0.73}_{-0.73}$} & $\mathbf{2.90}^{+0.24}_{-0.24}$ \\
\bottomrule
\end{tabular}
\end{adjustbox}
\caption{Transfer from single-game training: mean iterations to an exact equilibrium on the test games of each column, for models trained on 64$\times$64 games of one game. Offsets: 5th and 95th percentiles of the bootstrap distribution of the mean. Bold: fewest iterations among the methods trained on that game; grey: test game not seen in training.}
\label{tab:transfer-single}
\end{table}
\begin{table}[H]
\centering
\small
\setlength{\tabcolsep}{4pt}
\begin{adjustbox}{max width=\textwidth}
\begin{tabular}{lccccc}
\toprule
Method & TTT & Kuhn & Connect 4 & Layered RPS & Random \\
\midrule
Double oracle & $6.54^{+0.41}_{-0.39}$ & $9.97^{+0.38}_{-0.40}$ & $9.97^{+0.47}_{-0.48}$ & $22.96^{+1.98}_{-1.95}$ & $43.79^{+0.58}_{-0.57}$ \\
\midrule
\multicolumn{6}{l}{\emph{Trained on TTT + Kuhn}} \\
\quad PDO (local) & $5.18^{+0.34}_{-0.34}$ & $9.14^{+0.35}_{-0.37}$ & \textcolor{gray}{$8.44^{+0.44}_{-0.44}$} & \textcolor{gray}{$9.00^{+0.98}_{-0.91}$} & \textcolor{gray}{$\mathbf{43.47}^{+0.62}_{-0.63}$} \\
\quad PDO (global) & $\mathbf{2.32}^{+0.37}_{-0.34}$ & $\mathbf{7.22}^{+0.43}_{-0.46}$ & \textcolor{gray}{$\mathbf{6.19}^{+0.47}_{-0.46}$} & \textcolor{gray}{$\mathbf{3.17}^{+0.32}_{-0.31}$} & \textcolor{gray}{$44.27^{+0.54}_{-0.55}$} \\
\midrule
\multicolumn{6}{l}{\emph{Trained on TTT + Kuhn + Connect 4}} \\
\quad PDO (local) & $5.21^{+0.33}_{-0.32}$ & $9.08^{+0.36}_{-0.38}$ & $8.47^{+0.43}_{-0.43}$ & \textcolor{gray}{$8.68^{+0.75}_{-0.72}$} & \textcolor{gray}{$\mathbf{43.66}^{+0.57}_{-0.56}$} \\
\quad PDO (global) & $\mathbf{2.23}^{+0.32}_{-0.31}$ & $\mathbf{7.47}^{+0.45}_{-0.48}$ & $\mathbf{6.53}^{+0.48}_{-0.48}$ & \textcolor{gray}{$\mathbf{3.57}^{+0.38}_{-0.37}$} & \textcolor{gray}{$44.11^{+0.62}_{-0.60}$} \\
\midrule
\multicolumn{6}{l}{\emph{Trained on TTT + Kuhn + Connect 4 + Random}} \\
\quad PDO (local) & $5.38^{+0.36}_{-0.34}$ & $9.84^{+0.43}_{-0.45}$ & $8.65^{+0.44}_{-0.43}$ & \textcolor{gray}{$9.67^{+0.78}_{-0.75}$} & $43.22^{+0.60}_{-0.60}$ \\
\quad PDO (global) & $\mathbf{4.81}^{+0.38}_{-0.38}$ & $\mathbf{8.34}^{+0.50}_{-0.52}$ & $\mathbf{7.17}^{+0.54}_{-0.53}$ & \textcolor{gray}{$\mathbf{3.13}^{+0.30}_{-0.28}$} & $\mathbf{42.54}^{+0.65}_{-0.63}$ \\
\bottomrule
\end{tabular}
\end{adjustbox}
\caption{Transfer from mixture training: as Table~\ref{tab:transfer-single}, for models trained on mixtures of games; grey: test game not in the mixture.}
\label{tab:transfer-mixture}
\end{table}
\begin{table}[H]
\centering
\small
\setlength{\tabcolsep}{4pt}
\begin{adjustbox}{max width=\linewidth}
\begin{tabular}{lcccc}
\toprule
Method & $64\times64$ & $128\times128$ & $256\times256$ & $512\times512$ \\
\midrule
\multicolumn{5}{l}{\emph{Tic-Tac-Toe}} \\
\quad Double oracle & $6.54^{+0.41}_{-0.39}$ & $6.45^{+0.53}_{-0.52}$ & $7.06^{+0.52}_{-0.50}$ & $6.36^{+0.37}_{-0.35}$ \\
\quad PDO (local) & $4.94^{+0.35}_{-0.34}$ & $5.07^{+0.51}_{-0.48}$ & $5.38^{+0.47}_{-0.44}$ & $5.18^{+0.42}_{-0.40}$ \\
\quad PDO (global) & $\mathbf{2.73}^{+0.40}_{-0.38}$ & $\mathbf{2.39}^{+0.49}_{-0.46}$ & $\mathbf{1.39}^{+0.28}_{-0.24}$ & $\mathbf{1.00}^{+0.00}_{-0.00}$ \\
\midrule
\multicolumn{5}{l}{\emph{Kuhn poker}} \\
\quad Double oracle & $9.97^{+0.38}_{-0.40}$ & $11.68^{+0.38}_{-0.37}$ & $13.33^{+0.32}_{-0.31}$ & $13.84^{+0.31}_{-0.32}$ \\
\quad PDO (local) & $9.47^{+0.38}_{-0.40}$ & $11.36^{+0.41}_{-0.41}$ & $13.12^{+0.30}_{-0.30}$ & $\mathbf{13.66}^{+0.35}_{-0.33}$ \\
\quad PDO (global) & $\mathbf{7.70}^{+0.48}_{-0.49}$ & $\mathbf{10.30}^{+0.45}_{-0.44}$ & $\mathbf{12.25}^{+0.38}_{-0.37}$ & $13.81^{+0.37}_{-0.36}$ \\
\midrule
\multicolumn{5}{l}{\emph{Connect Four}} \\
\quad Double oracle & $9.97^{+0.47}_{-0.48}$ & $15.22^{+0.47}_{-0.47}$ & $22.12^{+0.52}_{-0.51}$ & $30.08^{+0.37}_{-0.38}$ \\
\quad PDO (local) & $8.19^{+0.43}_{-0.42}$ & $13.54^{+0.47}_{-0.47}$ & $21.06^{+0.52}_{-0.51}$ & $29.73^{+0.42}_{-0.43}$ \\
\quad PDO (global) & $\mathbf{6.42}^{+0.47}_{-0.47}$ & $\mathbf{11.20}^{+0.49}_{-0.51}$ & $\mathbf{18.57}^{+0.54}_{-0.55}$ & $\mathbf{27.43}^{+0.39}_{-0.38}$ \\
\bottomrule
\end{tabular}
\end{adjustbox}
\caption{Size transfer: models trained on 64$\times$64 games of each game, tested on larger games of the same game. Mean iterations with the 5th and 95th percentiles of the bootstrap distribution of the mean; bold: fewest iterations.}
\label{tab:size}
\end{table}

\begin{figure}[H]
\centering
{\small
\textcolor[HTML]{2FA39A}{\rule[0.5ex]{1.2em}{1.6pt}}~Local Predictive DO\quad
\textcolor[HTML]{1C5CAB}{\rule[0.5ex]{1.2em}{1.6pt}}~Global Predictive DO\par}
\medskip
\begin{subfigure}[t]{0.245\linewidth}\centering\includegraphics[width=\linewidth]{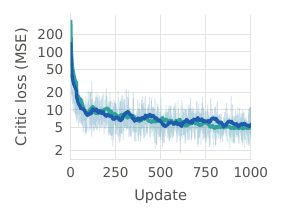}\caption{Tic-Tac-Toe}\end{subfigure}\hfill
\begin{subfigure}[t]{0.245\linewidth}\centering\includegraphics[width=\linewidth]{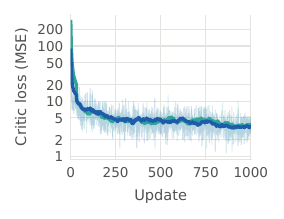}\caption{Kuhn poker}\end{subfigure}\hfill
\begin{subfigure}[t]{0.245\linewidth}\centering\includegraphics[width=\linewidth]{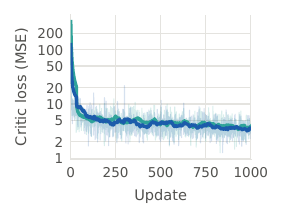}\caption{Connect Four}\end{subfigure}\hfill
\begin{subfigure}[t]{0.245\linewidth}\centering\includegraphics[width=\linewidth]{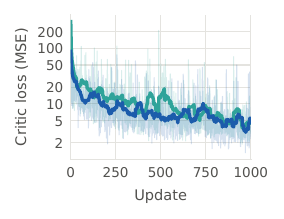}\caption{Layered RPS}\end{subfigure}
\caption{Critic loss during training for local and global Predictive DO with the default hyperparameters, trained on each game class. The loss is the mean squared error of the predicted number of remaining iterations, shown on a log scale. Thick lines are moving averages over $32$ updates, and faint lines are the logged values.}
\label{fig:critic-loss}
\end{figure}

\end{document}